\documentclass[aps,prl,reprint,superscriptaddress]{revtex4-2}
\usepackage{psfrag,slashed,cancel,array,graphicx,todonotes,hyperref}
\usepackage[utf8]{inputenc}
\usepackage{mathtools}
\allowdisplaybreaks[1]
\usepackage{mathrsfs}
\usepackage{multirow}
\usepackage{braket}
\usepackage{booktabs} 

\newcommand{\nn}{\nonumber}

\def\d{{\rm d}}
\newcommand{\dd}{\mathrm{d}}
\newcommand{\pT}[1]{p_{T,#1}}

\newcommand{\dNNLO}{\Delta\sigma_{\mathrm{NNLO}}}
\newcommand{\GeV}{\,\mathrm{GeV}}
\newcommand{\pb}{\,\mathrm{pb}}
\begin{document}

\author{Shen Fang}
\email{sfang23@m.fudan.edu.cn}
\affiliation{Department of Physics, Center for Field Theory and Particle Physics, and Key Laboratory of Nuclear Physics and Ion-beam Application (MOE), Fudan University, Shanghai 200433, China}
\author{Jun Gao}
\email{jung49@sjtu.edu.cn}
\affiliation{State Key Laboratory of Dark Matter Physics, Shanghai Key Laboratory for Particle Physics and Cosmology, Key Laboratory for Particle Astrophysics and Cosmology (MOE),
School of Physics and Astronomy, Shanghai Jiao Tong University, Shanghai 200240, China}
\affiliation{South China Center for Theoretical Particle and Nuclear Physics, NSFC,
Southern Center for Nuclear-Science Theory (SCNT), Institute of Modern Physics, Chinese Academy of Sciences, Huizhou 516000, China}
\author{Ding Yu Shao}
\email{dyshao@fudan.edu.cn}
\affiliation{Department of Physics, Center for Field Theory and Particle Physics, and Key Laboratory of Nuclear Physics and Ion-beam Application (MOE), Fudan University, Shanghai 200433, China}
\affiliation{Shanghai Research Center for Theoretical Nuclear Physics, NSFC and Fudan University, Shanghai 200438, China}
\affiliation{Center for High Energy Physics, Peking University, Beijing 100871, China}
\affiliation{South China Center for Theoretical Particle and Nuclear Physics, NSFC, Southern Center for Nuclear-Science Theory (SCNT), Institute of Modern Physics, Chinese Academy of Sciences, Huizhou 516000, China}
\author{Bin Zhou}
\email{zhoubin@hainanu.edu.cn}
\affiliation{Center for Theoretical Physics, Hainan University, Haikou 570228, China}
\affiliation{School of Physics and Optoelectronic Engineering, Hainan University,
Haikou 570228, China}

\raggedbottom
\title{Associated production of a vector boson and an identified hadron at NNLO in QCD}

\begin{abstract}
We present the first application of phase-space slicing to the production of a $Z$ or $W$ boson in association with an identified hadron in proton--proton collisions at next-to-next-to-leading order (NNLO) in QCD.
While the transverse momenta of the boson and the hadron need not balance even at Born level, collinear fragmentation preserves their back-to-back configuration in azimuth.
We exploit this observation to perform $q_T$ subtraction using a single component of the recoil, without reconstructing a jet.
For $Z$-tagged charged hadrons at the LHC, the NNLO corrections harden the transverse-momentum spectrum and reduce the scale dependence by more than a factor of three at large transverse momentum.
These results provide the perturbative input for a simultaneous determination of parton distribution and fragmentation functions at NNLO using LHC data.
\end{abstract}

\maketitle

\paragraph*{Introduction---}
In hadron collisions, the transverse momentum of a $Z$ or $W$ boson provides a reference scale for studying the fragmentation of the recoiling partons~\cite{Kartvelishvili:1995fr, Lokhtin:2004zb, Mironov:2007zz, Kunde:2009fyt, Neufeld:2010fj, Casalderrey-Solana:2015vaa, Kang:2019ahe, Liu:2023fsq, Caletti:2024xaw, Generet:2026vto}.
At Born level, a single parton balances the boson in the transverse plane, so that in the collinear approximation the ratio of the hadron's transverse momentum to that of the boson gives the fraction of the parton's light-cone momentum carried by the hadron.
The transverse-momentum spectrum of hadrons produced opposite the boson probes both quark and gluon fragmentation.
In addition, the correlation between the charges of the hadron and the $W$ boson provides sensitivity to the flavor dependence of the proton parton distribution functions (PDFs)~\cite{Baur:1993zd, CDF:2007raw, Bevilacqua:2021ovq, Generet:2026ocb}.
ATLAS and CMS measured charged-hadron spectra opposite a $Z$ boson in $pp$ and PbPb collisions without requiring a reconstructed jet, using the $pp$ result as a baseline for studying medium-induced modifications of fragmentation functions (FFs)~\cite{ATLAS:2020wmg, CMS:2021otx}.
In $Z$-tagged jets, LHCb measured the hadron's longitudinal momentum fraction and its transverse momentum relative to the jet axis for both inclusive and identified charged hadrons~\cite{LHCb:2019qoc, LHCb:2022rky}.
The associated production of a charmed meson $D$ with a $W$ boson, predominantly via $sg\to W^-c(D)$ and $\bar{s}g\to W^+\bar{c}(D)$, has been measured by both ATLAS and CMS~\cite{ATLAS:2014jkm, CMS:2018dxg,ATLAS:2023ibp} and provides a direct probe of the strange-quark PDF~\cite{Baranov:2015nma,Anderson:2024evk,Generet:2025bqx, Alanko:2026hoc}, which remains relatively poorly constrained. 
The cross section for the associated production of a vector boson and a hadron ($Vh$) in $pp$ collisions factorizes at leading power into convolutions of PDFs and FFs, which are universal long-distance inputs, with short-distance coefficient functions~\cite{Collins:1989gx}.  
The latter can be calculated perturbatively in QCD. 
For instance, the next-to-leading order (NLO) corrections for $Vh$ production are available in Refs.~\cite{Liu:2023fsq, Caletti:2024xaw}. 
The ATLAS and CMS measurements of $Zh$ production have been included in a global NLO analysis of FFs for light charged hadrons~\cite{Gao:2024nkz, Gao:2024dbv} and were found to be consistent with world data from $e^+e^-$ annihilation, semi-inclusive deep-inelastic scattering, and single-inclusive hadron production in $pp$ collisions.
Progress in next-to-next-to-leading order (NNLO) calculations for semi-inclusive processes at the LHC has been limited by the difficulty of consistently treating soft and collinear radiation in the presence of identified hadrons~\cite{Czakon:2021ohs, Gehrmann:2022pzd, Bonino:2024adk}. 
Several such calculations have recently been performed using local subtraction methods~\cite{Czakon:2025yti, Generet:2025bqx, Fiore:2026pot, Fiore:2026afp}.
Combining NNLO calculations with precision data on hadron production at the LHC can lead to more comprehensive analyses of both FFs~\cite{Gao:2025hlm} and PDFs~\cite{Generet:2026ocb}.
In this Letter, we present the first NNLO calculation based on phase-space slicing for identified-hadron production in $pp$ collisions, using the boson--hadron azimuthal decorrelation as the slicing variable for $Vh$ production at the LHC.
The original $q_T$-subtraction method exploits the fact that the transverse momentum of a color-singlet system vanishes at Born level~\cite{Catani:2007vq, Catani:2009sm}.
The method has recently been generalized to semi-inclusive deep-inelastic scattering~\cite{Gao:2026tnd, Dong:2026eas, Dong:2026uvw, Dong:2026eho}, and the two-dimensional formulation used in the N$^3$LO calculation~\cite{Dong:2026uvw} also applies to single-inclusive hadron production in $e^+e^-$ annihilation, for which the coefficient functions are known analytically at N$^3$LO~\cite{He:2025hin}.
In $Vh$ production, however, the transverse momentum of the $Vh$ pair need not vanish even at Born level, since the hadron carries only a fraction of the momentum of the recoiling parton.
Collinear fragmentation preserves the azimuth of the parent parton, so that the component of the hadron momentum normal to the beam--boson plane vanishes at Born level for any fragmentation fraction.
Ref.~\cite{Fu:2024fgj} proposed using the out-of-plane recoil as a slicing variable for processes with planar Born kinematics.
Ref.~\cite{Dong:2026eas} used the recoil normal to the beam--jet plane to calculate hadron production at finite transverse momentum in deep-inelastic scattering at NNLO.
In our case, the beam axis and the boson momentum define the scattering plane, so no jet reconstruction is required.
For $pp\to V+h+X$, we use transverse-momentum-dependent (TMD) factorization to calculate the leading-power contribution below the cut on the azimuthal decorrelation $\delta\phi$. 
Above the cut, we calculate the resolved contribution at NLO using the {\tt FMNLO} framework~\cite{Liu:2023fsq}.
We use the momentum sum rule of FFs to recover the inclusive $Z$ transverse-momentum spectrum at NNLO, which we compare against results in Ref.~\cite{Gehrmann-DeRidder:2016cdi}. 
We calculate the NNLO corrections to the transverse-momentum spectrum of inclusive charged hadrons recoiling against a $Z$ boson, which stabilize the theoretical predictions for the spectrum measured by CMS~\cite{CMS:2021otx}.
Similarly, we calculate the NNLO corrections to the transverse-momentum spectrum of $D$ mesons produced in association with a $W$ boson and compare our results with the independent calculation of Ref.~\cite{Generet:2025bqx}.

\medskip

\paragraph*{Phase-space slicing for $pp\to Z+h+X$---}\label{sec:method}
We consider identified-hadron production in association with a $Z$ boson at finite transverse momentum,
\begin{align}
 p(P_1)+p(P_2)\longrightarrow Z(q)(\to \ell^++\ell^-)+h(p_h)+X\,,
\end{align}
where $s=(P_1+P_2)^2$ is the squared hadronic center-of-mass energy. 
The boson has transverse momentum $\vec q_T$ of magnitude $q_T=\pT{Z}$ and rapidity $y_Z$.
We have $q^2=M_Z^2$ for a stable on-shell $Z$ boson and $q^2=m_{\ell\ell}^2$ for a lepton pair of invariant mass $m_{\ell\ell}$.
The hadron has transverse momentum $\pT{h}$ and pseudorapidity $\eta_h$.

At Born level, the boson recoils against a single parton in $q\bar q\to Zg$, $qg\to Zq$, and the crossed and charge-conjugate channels. 
In the collinear approximation, the hadron and its parent parton have the same azimuth. 
Our slicing variable is the azimuthal decorrelation
\begin{align}\label{eq:delta}
 \delta\phi=\pi-\Delta\phi_{Zh}\,,
\end{align}
where $\Delta\phi_{Zh}\in[0,\pi]$ is the azimuthal angle difference between the $Z$ boson and the hadron. 
We take the $z$ axis along the beam and the $x$ axis along $\vec q_T$, so that $p_{y,h}$ is the hadron momentum component perpendicular to the scattering plane. 
In the back-to-back limit, $|p_{y,h}|=\pT{h}\sin\delta\phi\simeq\pT{h}\delta\phi$.

For an observable $\mathcal O$, we introduce a phase-space cutoff $\delta\phi^{\rm cut}$ and write
\begin{align}\label{eq:partition}
 \frac{\dd\sigma}{\dd\mathcal O}
 &=\int_0^{\delta\phi^{\rm cut}}\dd\delta\phi\,
 \frac{\dd\sigma}{\dd\mathcal O\,\dd\delta\phi}
 +\int_{\delta\phi^{\rm cut}}^{\delta\phi^{\rm max}}\dd\delta\phi\,
 \frac{\dd\sigma}{\dd\mathcal O\,\dd\delta\phi}\,,
\end{align}
where $\delta\phi^{\rm max}$ is the largest decorrelation allowed by the cuts.
Below the cut, we retain the leading-power (LP) terms in the back-to-back limit. 
The logarithms of $\delta\phi^{\rm cut}$ cancel between the two contributions, leaving power corrections that vanish as $\delta\phi^{\rm cut}\to0$.
The same slicing procedure applies to $pp\to W^\pm+h+X$, with the corresponding charged-current amplitudes.

Nonzero $\delta\phi$ requires at least two final-state partons. 
Above the cut, we therefore need $Z$ plus two-parton production only through NLO. 
We use the one-loop $ij\to Zkl$ and tree-level $ij\to Zklm$ amplitudes~\cite{Bern:1997sc, Campbell:2002tg, Campbell:2003hd, Campbell:2010ff}. 
For dilepton observables, we include the decay $Z\to\ell^+\ell^-$ in the amplitudes. 
We evaluate this contribution within the {\tt FMNLO} framework~\cite{Liu:2023fsq}, which combines dipole subtraction~\cite{Catani:1996vz} with phase-space slicing.
For the unresolved contribution we use TMD factorization in soft-collinear effective theory~\cite{Bauer:2000yr, Bauer:2001ct, Bauer:2001yt, Bauer:2002nz, Beneke:2002ph}. 
The angular measurement constrains a single recoil component at leading power. 
Introducing the Fourier variable $b$ conjugate to $p_{y,h}/z_h$, we obtain~\cite{Chien:2020hzh, Chien:2022wiq, Fang:2023thw, Fang:2024auf, Fu:2024fgj, Dong:2026eas, Dong:2026uvw}
\begin{align} \label{eq:fact_phi_jet}
      &\frac{\d\sigma_{\text{LP}}}{\d {\cal PS} \, \d p_{y,h}} = \int \frac{\d b}{2\pi}e^{i p_{y,h} b/{z_h}}  \sum_{ijk} H_{ij\to Zk}\nn\\
  &\hspace{0.5cm}\times  {\cal B}_{i/p}(x_1,b)\,
  {\cal B}_{j/p}(x_2,b)\,
      {\cal D}_{h/k}(z_h,b)  \, S_{ij k}(b)\,. 
\end{align}
Here $H_{ij\to Zk}$ is the hard function, $\mathcal B_{i/p}$ and $\mathcal B_{j/p}$ are the TMD beam functions, and $\mathcal D_{h/k}$ is the TMD FF. 
The soft function $S_{ijk}$ describes soft radiation from the three colored partons. 
Scale arguments and polarization indices are implicit.
For a stable $Z$ boson, $\d{\cal PS}=\d y_Z\,\d \eta_h\,\d\pT{Z}\,\d\pT{h}$. 
For $Z\to\ell^+\ell^-$, $\d{\cal PS}$ also includes $\d m_{\ell\ell}^2\,\d\pT{\ell}\,\d\eta_\ell$, where $\pT{\ell}$ and $\eta_\ell$ denote the transverse momentum and pseudorapidity of one of the charged leptons in the lab frame.
The incoming momentum fractions $x_{1,2}$ and the fragmentation fraction $z_h$ entering the factorization formula~\eqref{eq:fact_phi_jet} are given by
\begin{equation}\label{eq:bornfractions}
 x_{1,2}=\frac{m_{T,Z}e^{\pm y_Z}+\pT{Z}e^{\pm \eta_h}}{\sqrt{s}}\,,
 \qquad z_h=\frac{\pT{h}}{\pT{Z}}\,,
\end{equation}
where $m_{T,Z}=\sqrt{q^2+\pT{Z}^2}$ is the transverse mass of the $Z$ boson.
At leading power, the cut $\delta\phi<\delta\phi^{\rm cut}$ corresponds to $\lvert p_{y,h}\rvert/z_h<\pT{Z}\delta\phi^{\rm cut}$.

At NNLO accuracy, we expand Eq.~\eqref{eq:fact_phi_jet} to ${\cal O} (\alpha_s^2)$ relative to the Born cross section. 
The dependence on the rapidity scale $\nu$ cancels in the product. 
We use a common renormalization and factorization scale $\mu=\mu_R=\mu_F=\mu_D$. 
We obtain the hard functions from the $ij\to Zk$ amplitudes through two loops~\cite{Garland:2002ak, Gehrmann:2009vu, Becher:2013vva}. 
For dilepton observables, $H_{ij\to Zk}$ is also modified to include the decay $Z\to\ell^+\ell^-$.
At small $b$, we match the TMD beam and fragmentation functions onto the collinear PDFs and FFs, respectively~\cite{Collins:2011zzd, Boussarie:2023izj}.
\begin{align}\label{eq:tmdmatch}
 {\cal B}_{i/p}(x,b)
 &=\sum_a\int_x^1\frac{\dd\xi}{\xi}\,
 {\cal I}_{i/a}(\xi,b)\,f_{a/p}(x/\xi)\,,\nn\\
 {\cal D}_{h/k}(z_h,b)
 &=\frac{1}{z_h^2}\sum_c\int_{z_h}^1\frac{\dd\zeta}{\zeta}\,
 {\cal C}_{c/k}(\zeta,b)\,d_{h/c}(z_h/\zeta)\,.
\end{align}
Here $f_{a/p}$ and $d_{h/c}$ are the collinear PDFs and FFs, and the matching coefficients $\mathcal I$ and $\mathcal C$ are known through two loops~\cite{Catani:2011kr, Catani:2012qa, Gehrmann:2012ze, Gehrmann:2014yya, Luebbert:2016itl, Echevarria:2016scs, Luo:2019hmp, Luo:2019bmw}.
Beyond LO, we also include the linearly polarized components of the gluon TMD beam and fragmentation functions~\cite{Catani:2010pd, Chien:2020hzh, Gao:2023ivm, Dong:2026eas}.
Through two loops, color conservation eliminates the connected three-line contribution to $S_{ijk}$~\cite{Gao:2023ivm}.
Since boosts in the scattering plane leave $p_{y,h}$ unchanged, each dipole contribution can be obtained from the standard NNLO TMD soft function~\cite{Echevarria:2015byo, Luebbert:2016itl} by a rescaling of $\nu$~\cite{Gao:2019ojf, Chien:2020hzh, Chien:2022wiq, Gao:2023ivm}.
\medskip

\paragraph*{Inclusive momentum projection---}
At $\pT{Z}>0$, we can recover the inclusive $Z$ spectrum by projecting each hadron's transverse momentum onto the recoil direction. 
Summing over all hadron species and integrating over the full hadron phase space, we obtain
\begin{align}\label{eq:inclusiveprojection}
 \frac{\dd\sigma_{Z+X}}{\dd\Pi_Z}
 &=\sum_h\int\dd\Pi_h\,
 \left(-\frac{\vec p_{T,h}\cdot\vec q_T}{q_T^2}\right)
 \frac{\dd\sigma_{Z+h+X'}}{\dd\Pi_{Z}\,\dd\Pi_h}\,,
\end{align}
where $\Pi_Z$ denotes the measured boson variables and $\dd\Pi_h=\dd^2\vec p_{T,h}\,\dd \eta_h$. 
The weight in Eq.~\eqref{eq:inclusiveprojection} is the variable $x_E$ used in photon--hadron correlations~\cite{PHENIX:2009cvn}, with the $Z$ boson in place of the photon.

In collinear factorization, $\vec p_{T,h}=z\vec p_{T,i}$ for a hadron carrying a fraction $z$ of the momentum of parton $i$. 
The weight is linear in $z$, so the FFs enter only through their momentum sum rule, $\sum_h\int_0^1\dd z\,z\,d_{h/i}(z,\mu_D)=1$~\cite{Berman:1971xz, Collins:1981uw}. 
The transverse momenta of the recoiling partons sum to $-\vec q_T$, and hence their weights add to unity in each event. 
For scales independent of the hadron tag, Eq.~\eqref{eq:inclusiveprojection} holds order by order in perturbation theory.

\medskip

\paragraph*{Cutoff dependence---}
The angular cut constrains only the component of the recoil normal to the scattering plane.
Even in the back-to-back limit, the boson and the hadron can therefore be accompanied by additional hard radiation in this plane.
Such configurations give a finite contribution to the angular distribution at $\delta\phi=0$ and hence generate a power correction linear in $\delta\phi^{\rm cut}$.

\begin{figure}[t]
  \centering
  \includegraphics[width=\columnwidth]{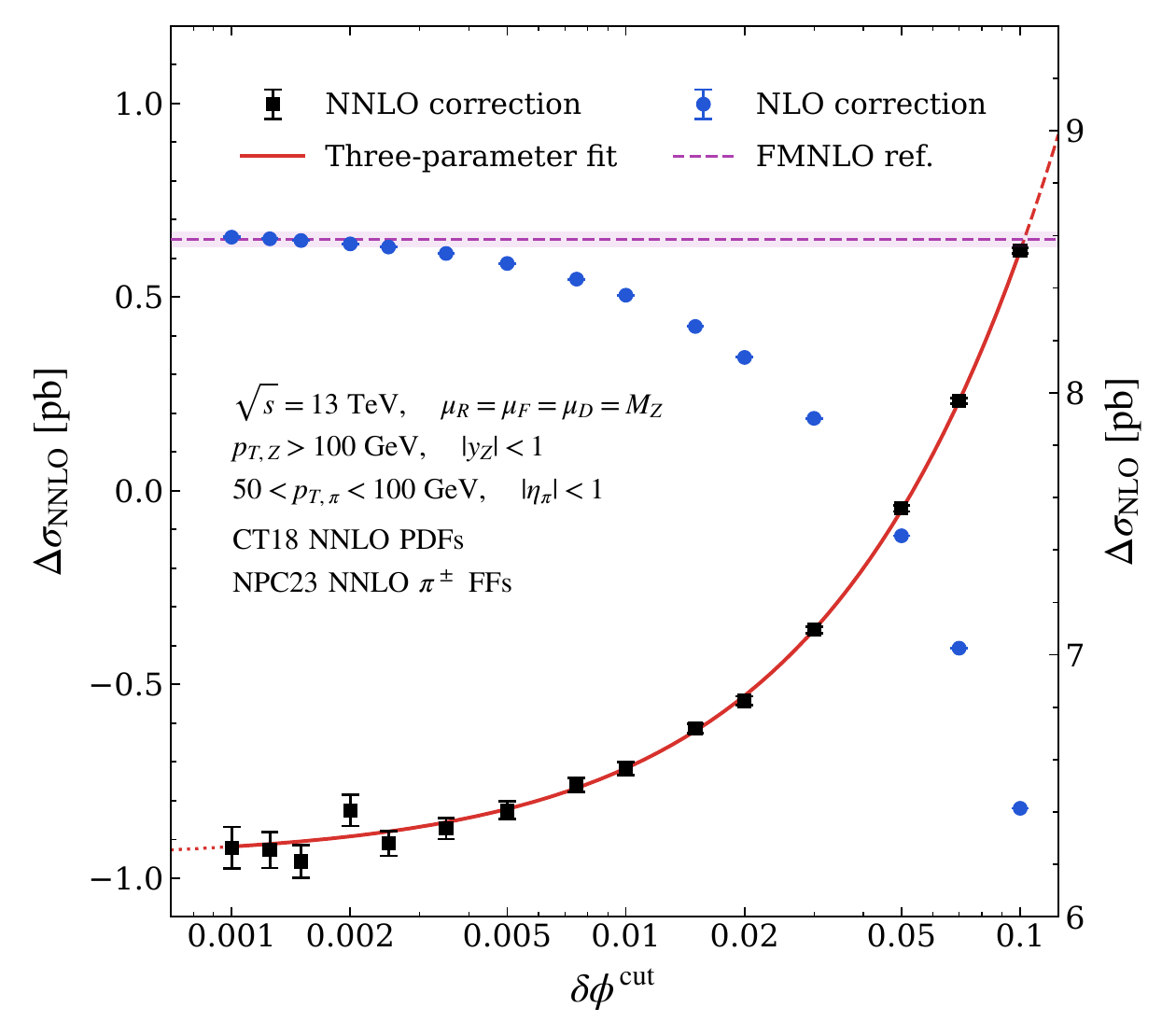}
  \caption{
  NLO (blue circles, right axis) and NNLO (black squares, left axis)  corrections to $pp\to Z+\pi^\pm+X$ as functions of  $\delta\phi^{\rm cut}$ for the cuts in Eq.~\eqref{eq:pioncuts}.
  The purple dashed line and shaded band show the {\tt FMNLO}  reference and its MC uncertainty.
  The solid red curve shows the three-parameter fit in  Eq.~\eqref{eq:taufit} to all 15 NNLO points.
  The dotted and dashed segments extend below and above the  fitted range, respectively.
  The error bars indicate the MC uncertainties.
  }
  \label{fig:tau}
\end{figure}

To study the cutoff dependence numerically, we consider charged-pion production, $pp\to Z+\pi^\pm+X$, at $\sqrt{s}=13\,\mathrm{TeV}$ with an on-shell $Z$ boson and impose the cuts
\begin{align}\label{eq:pioncuts}
    \pT{Z}>100\GeV\,,\qquad |y_Z|<1\,,\nn\\
    50<\pT{\pi}<100\GeV\,,\qquad |\eta_\pi|<1\,.
\end{align}
We use the central set of CT18 NNLO PDFs~\cite{Hou:2019efy} and NPC23 NNLO pion FFs~\cite{Gao:2025hlm} at all perturbative orders, with $\mu_R=\mu_F=\mu_D=M_Z$.
Figure~\ref{fig:tau} shows the dependence of the QCD corrections on $\delta\phi^{\rm cut}$.
The NLO correction agrees with the independent reference result from {\tt FMNLO} within its Monte Carlo (MC) uncertainty for $\delta\phi^{\rm cut}\lesssim 0.003$.
For $\delta\phi^{\rm cut}\lesssim 0.004$, the NNLO corrections are consistent with a constant within the numerical uncertainties.
The NNLO corrections for typical cutoff choices are $\dNNLO=-0.92(5)\pb$ and $-0.82(2)\pb$ at $\delta\phi^{\rm cut}=0.001$ and $0.005$, respectively.
To estimate the residual cutoff dependence at NNLO, we fit the $15$ points in the range $0.001\leq\delta\phi^{\rm cut}\leq0.1$ to the ansatz
\begin{equation}\label{eq:taufit}
  f(x)=d_0+x\bigl(a_0+a_1\ln x\bigr)\,,
  \qquad x=\delta\phi^{\rm cut}\,.
\end{equation}
The fit yields an extrapolated value of $d_0=-0.950(13)\pb$ with $\chi^2/N_{\rm dof}=10.08/12$.
We leave a systematic study of the leading power corrections and their logarithmic structure to future work.

\medskip

\begin{table}[t]
  \centering
  \caption{
  Bin-integrated QCD corrections (in pb) for inclusive $Z$ production in comparison to results shown in Figure~10 of Ref.~\cite{Gehrmann-DeRidder:2016cdi} with different kinematic bins.
  The numbers in parentheses indicate the MC uncertainties.
  }
  \label{tab:inclusive-z-benchmark}
  \vspace{0.3cm}
  \small
  \setlength{\tabcolsep}{2.5pt}
  \begin{tabular}{@{}ccccc@{}}
    \hline\hline
    & & \multicolumn{2}{c}{This work} & {Reference} \\
    \cline{3-4}
    $\pT{Z}$ [GeV] & $|y_Z|$
      & $\Delta\sigma_{\rm NLO}$ & $\Delta\sigma_{\rm NNLO}$
      & $\Delta\sigma_{\rm NNLO}$ \\
    \hline
     40--60  & 0--0.4
       & +2.200(8)  & +0.53(7)   & +0.46  \\
    100--120 & 0--0.4
       & +0.240(2)  & +0.054(7) & +0.052 \\
    100--120 & 0.8--1.2
       & +0.230(6) & +0.051(8)  & +0.051 \\
    \hline\hline
  \end{tabular}
\end{table}

\paragraph*{Inclusive $Z$ benchmark---}
We test the inclusive momentum projection in Eq.~\eqref{eq:inclusiveprojection} for the dimuon decay channel of the $Z$ boson at $\sqrt{s}=8\,\mathrm{TeV}$ with an invariant-mass window of $81<m_{\mu\mu}<101\GeV$. 
For $\delta\phi^{\rm cut}=0.0025$, our NNLO
corrections to the cross sections agree with results in Ref.~\cite{Gehrmann-DeRidder:2016cdi} within uncertainties as shown in Table~\ref{tab:inclusive-z-benchmark}.
We have selected three typical kinematic bins in rapidity and transverse momentum of the $Z$ boson.
In our calculations the MC uncertainties are still significant and can be reduced with more statistics.

\medskip

\begin{figure}[t]
  \centering
  \includegraphics[width=\columnwidth]{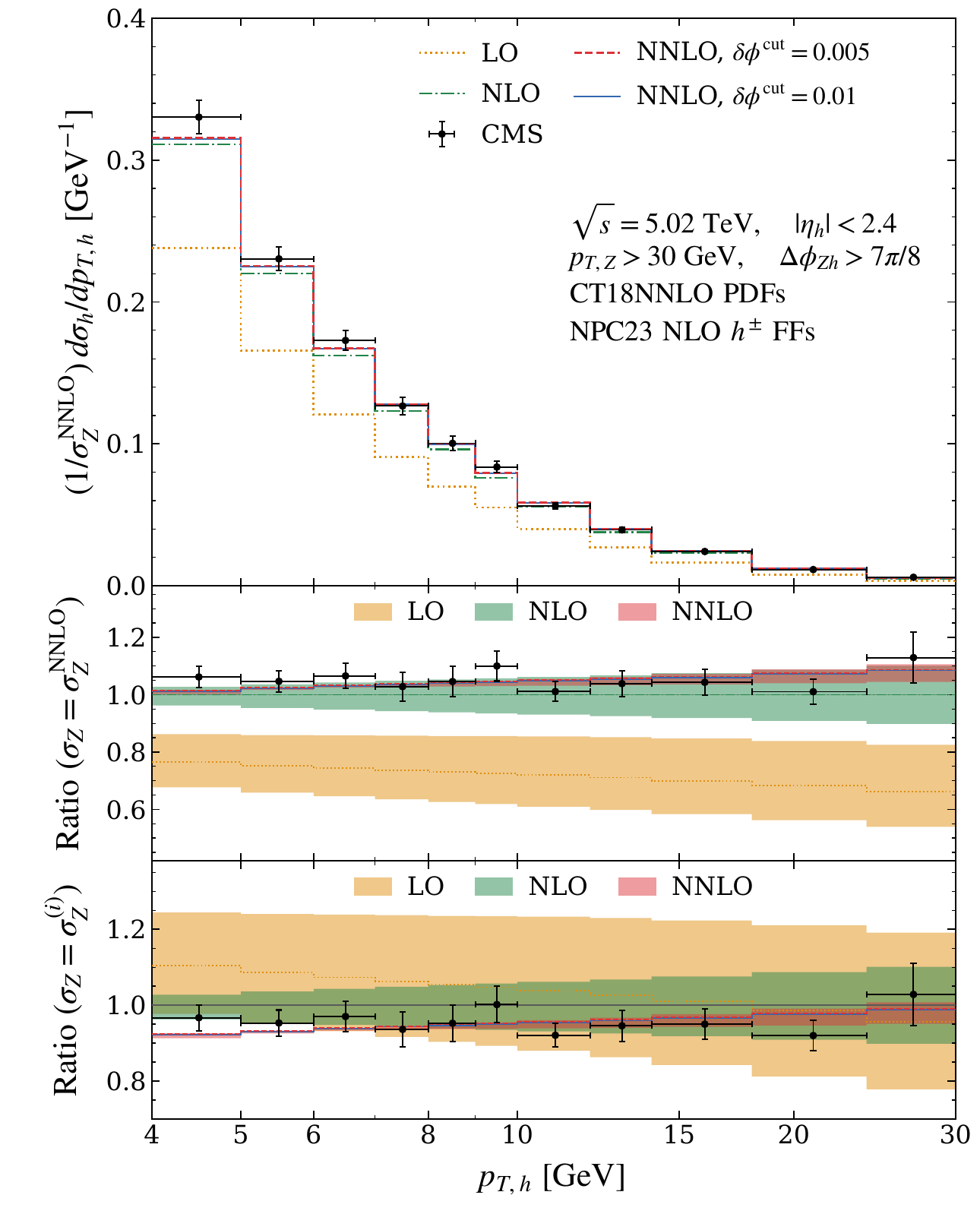}
  \caption{
  Charged-hadron multiplicities differential in the hadron transverse momentum, compared with CMS data at $\sqrt{s}=5.02\,\mathrm{TeV}$~\cite{CMS:2021otx}.
  The orange dotted and green dash-dotted curves show the LO and NLO predictions, respectively.
  The red dashed and blue solid curves show the NNLO predictions for $\delta\phi^{\rm cut}=0.005$ and $0.01$, respectively.
  The upper and middle panels use a common NNLO normalization for the inclusive $Z$ cross section, whereas the lower panel uses the same perturbative order for the numerator and denominator.
  The two lower panels show ratios to the corresponding central NLO prediction.
  The colored bands indicate scale variations in the $Z+h^\pm$ cross section.
  The experimental errors combine statistical and systematic uncertainties in quadrature.
  }\label{fig:cms}
\end{figure}

\paragraph*{Predictions for the CMS $Z+h$ spectrum---}\label{sec:data}
CMS measured the charged-hadron transverse-momentum spectrum in $Z$-tagged events in $pp$ collisions at $\sqrt{s}=5.02\,\mathrm{TeV}$,
normalized to the total number of selected $Z$ bosons~\cite{CMS:2021otx}.
We treat the $Z$ boson as stable and calculate the corresponding $h^\pm$ spectrum in the kinematic region
\begin{align}\label{eq:cmscuts}
    \pT{Z}&>30\GeV\,,\qquad |\eta_h|<2.4\,,\nn\\
    \Delta\phi_{Zh}&>7\pi/8\,,\qquad 4<\pT{h}<30\GeV\,.
\end{align}
We use the central set of CT18 NNLO PDFs~\cite{Hou:2019efy} and NPC23 NLO charged-hadron FFs~\cite{Gao:2024dbv} at all perturbative orders, with a common dynamical scale
\begin{align}
    \mu_R=\mu_F=\mu_D=m_{T,Z}\,.
\end{align} 
In our theoretical predictions the hadron production cross sections differential in $\pT{h}$ have been divided by the inclusive $Z$-boson production cross section in the same kinematic region.
The latter is calculated up to NNLO in QCD. 
Figure~\ref{fig:cms} compares our predictions with CMS data.
The upper panel shows the charged-hadron multiplicity as a function of $p_{T,h}$ at LO, NLO, and NNLO.
In the middle and lower panels, we show ratios of all predictions and data to the central prediction at NLO, with the inclusive $Z$ cross section set to the NNLO value or to the value at the same order as the hadron cross sections, respectively.
The colored bands are obtained by varying the common scale $\mu$ up and down by a factor of two about $m_{T,Z}$ in the $Z+h^\pm$ cross section, keeping $\sigma_Z$ fixed at its central value.
We find that the NLO predictions in general agree with the CMS data within experimental uncertainties, though the scale variations can still reach 10\% at large transverse momentum.
That is expected since the CMS data were included in the global analysis of the NPC23 FFs~\cite{Gao:2024dbv}.
The inclusion of the NNLO corrections further improves the agreement with the data in most bins and substantially reduces the scale dependence.
At large $p_{T,h}$, the relative scale band decreases from about $10\%$ at NLO to less than $3\%$ at NNLO.
The NNLO correction to the $Z+h^\pm$ cross section is positive throughout the displayed range and hardens the spectrum, increasing the NLO hadron cross sections by $1\%$ in the $4$--$5\GeV$ bin and $9\%$ in the $24$--$30\GeV$ bin.  
We also compare the NNLO results using cutoff values of $\delta\phi^{\rm cut}=0.005$ and $0.01$, and the differences are negligible.

\medskip

\begin{figure}[t]
  \centering
  \includegraphics[width=\columnwidth]{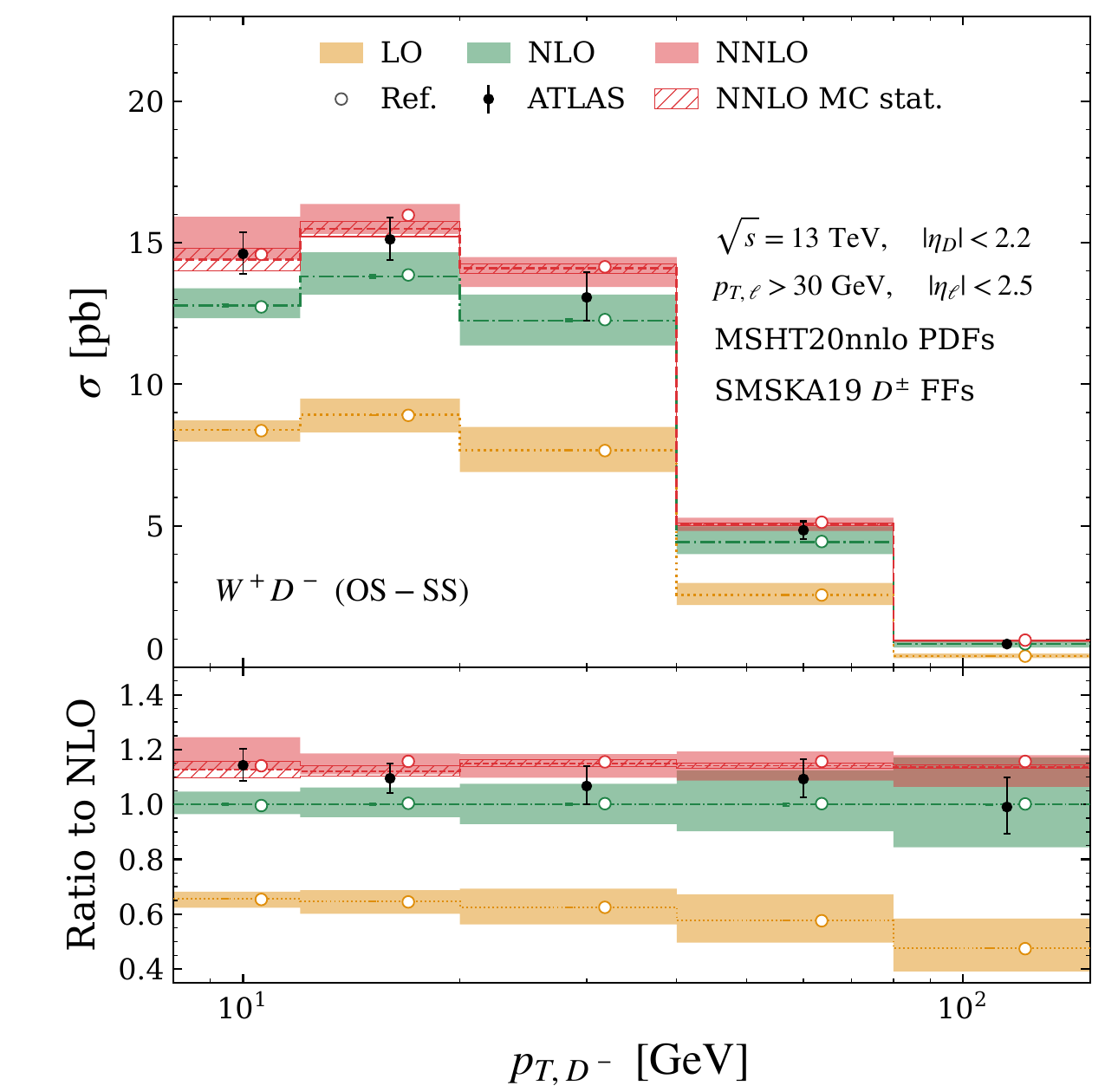}
  \caption{
    The OS--SS cross section of $W^+D^-$ production in bins of the $D$ meson transverse momentum, compared with
    the reference results~\cite{Generet:2025bqx}
    (open circles) and the ATLAS data~\cite{ATLAS:2023ibp}
    (black points).
    The lower panel shows ratios to our central prediction at NLO.
  The colored bands indicate scale variations of our predictions.
  The hatched bands represent the MC uncertainties of our NNLO prediction.
  The experimental errors combine statistical and systematic uncertainties in quadrature.
  }
  \label{fig:atlas_pth}
\end{figure}

\paragraph*{Predictions for the ATLAS $W+D$ spectrum---}
We calculate the $WD$ production cross sections at the LHC with $\sqrt{s}=13\,\mathrm{TeV}$, specifically the OS--SS cross sections $\sigma(W^+D^-)-\sigma(W^+D^+)$ in bins of the $D$ meson transverse momentum for a single charged lepton flavor in the $W$ decays.
We adopt the fiducial cuts in the ATLAS measurement~\cite{ATLAS:2023ibp},
$\pT{\ell}>30\GeV$, $|\eta_\ell|<2.5$,
$\pT{D}>8\GeV$, and $|\eta_D|<2.2$.
Following Ref.~\cite{Generet:2025bqx}, we use MSHT20nnlo
PDFs~\cite{Bailey:2020ooq} and SMSKA19 $D^\pm$
FFs~\cite{Salajegheh:2019nea} at all perturbative orders,
with $\mu_R=\mu_F=\mu_D=m_{T,W}$.
Figure~\ref{fig:atlas_pth} compares our predictions calculated with
$\delta\phi^{\rm cut}=0.005$ to the reference
results of Ref.~\cite{Generet:2025bqx} and the ATLAS data.
We find excellent agreement of the LO and NLO cross sections with the reference results.
They also agree at NNLO within the MC uncertainties of our numerical calculations as represented by the hatched bands.
The NNLO corrections increase the normalization by about 15\% without changing the shape of the transverse-momentum spectrum, and lead to a slightly better description of the ATLAS data. 
The scale variations are calculated by simultaneously varying the scales by a factor of two, which are reduced significantly at NNLO, especially at large transverse momentum.

\medskip

\paragraph*{Summary and outlook---}\label{sec:conclusions}
In this Letter, we have presented the first NNLO QCD calculation based on phase-space slicing for the associated production of a vector boson and an identified hadron in $pp$ collisions.
Our slicing variable, the boson--hadron azimuthal decorrelation, is sensitive at leading power only to the component of the transverse momentum imbalance normal to the beam--boson plane.
As a check of our calculation, we have used the FF momentum sum rule to recover the inclusive $Z$ transverse-momentum spectrum at NNLO.
For $Z+h^\pm$ production, the NNLO corrections harden the charged-hadron transverse-momentum spectrum and substantially reduce the scale dependence.
For the CMS cuts, the relative correction to the differential cross section increases from about $1\%$ in the lowest $\pT{h}$ bin considered to $9\%$ in the highest bin.
For $W^+D^-$ production, the NNLO corrections increase the OS--SS cross section by about $15\%$ and slightly improve the agreement with the ATLAS data.
The $Z$-tagged hadron spectra measured at the LHC already enter global analyses of FFs at NLO~\cite{Gao:2024nkz, Gao:2024dbv}.
Our results provide the short-distance coefficient functions needed to extend the analyses to NNLO.
It will be particularly interesting to perform a simultaneous determination of PDFs and FFs at NNLO, taking advantage of the sensitivity of $Z+h$ production to quark and gluon fragmentation and of $W^\pm D$ production to the strange-quark content of the proton.

\medskip

\paragraph*{Note added---}
While this Letter was in preparation, Ref.~\cite{Fiore:2026afp} presented NNLO QCD predictions for identified-hadron production in $Z$-tagged jets using the antenna subtraction method implemented in \texttt{NNLOJET}~\cite{NNLOJET:2025rno}.
Our calculation is complementary, employing phase-space slicing to obtain the inclusive charged-hadron spectrum in association with a $Z$ boson without requiring jet reconstruction.

\medskip

\paragraph*{Acknowledgments---}
J.~G. is supported by the National Natural Science Foundation of China (NSFC) under Grant No.~12275173, No.~12647103, and the Shanghai Municipal Education Commission under Grant No.~2024AIZD007.
S.~F. and D.~Y.~S. are supported by the National Natural Science Foundation of China under Grant No.~12675099, No.~12690091, No.~12275052, No.~12147101, No.~12547102, No.~12647103, and the Innovation Program for Quantum Science and Technology under Grant No.~2024ZD0300101.
B.~Z. is supported by the National Natural Science Foundation of China under Grant No.~12605143 and the Hainan University Startup Fund under Grant No.~XJ2600002569.
The computations in this paper were run on the Siyuan-1 cluster supported by the Center for High Performance Computing at Shanghai Jiao Tong University.

\bibliographystyle{apsrev4-2}
\bibliography{refs}

\end{document}